\documentclass[aps,prb,reprint,superscriptaddress,longbibliography,floatfix]{revtex4-2}
\usepackage[T1]{fontenc}
\usepackage{lmodern}
\usepackage{amsmath,amssymb,bm,graphicx,booktabs,xcolor}
\usepackage[colorlinks=true,linkcolor=blue,citecolor=blue,urlcolor=blue]{hyperref}
\newcommand{\kk}{\mathbf{k}}
\newcommand{\qq}{\mathbf{q}}
\newcommand{\RR}{\mathbf{R}}
\newcommand{\ii}{\mathrm{i}}
\newcommand{\dd}{\mathrm{d}}
\newcommand{\tr}{\operatorname{Tr}}
\newcommand{\sgn}{\operatorname{sgn}}
\newcommand{\hc}{\mathrm{H.c.}}
\graphicspath{{figures/}}
\begin{document}
\makeatletter
\def\label#1{\@bsphack\protected@write\@auxout{}{\string\newlabel{#1}{{\@currentlabel}{\thepage}{\@currentlabelname}{\@currentHref}{}}}\@esphack}
\let\ltx@label\label
\makeatother
\title{Arbitrary Rotational Symmetry and High-Order van Hove Saddles \mbox{in Three-Band Models}}
\author{Dongxiang Zhou}
\affiliation{College of Physics and Optoelectronic Engineering, Shenzhen University, Shenzhen 518060, China}
\author{Luyang Wang}
\email[Corresponding author: ]{wangly@szu.edu.cn}
\affiliation{College of Physics and Optoelectronic Engineering, Shenzhen University, Shenzhen 518060, China}
\date{\today}

\begin{abstract}
The order of rotational symmetry on a periodic lattice is restricted to $N=1,2,3,4$ or $6$. However, other orders may emerge in low-energy effective models. Here, we construct two-dimensional three-band models with pseudospin--momentum coupling that can realize an arbitrary discrete rotational symmetry $C_N$. Two angular momentum algebras, spin-1 and spin-1/2, are chosen from the $\mathfrak{su}(3)$ algebra. They share a Gell-Mann generator that rotates the two pseudospins through different angles. These rotations, together with the momentum windings of the couplings, determine the $C_N$ symmetry of the model. For every $N\geq 3$, an isolated middle band has a van Hove singularity with density of states $\rho(E)\propto |E|^{2/N-1}$. We examine in particular the fivefold case, which requires only terms up to second order in momentum. Physical quantities including the energy spectrum, Berry curvature, and dielectric function are shown to exhibit fivefold rotational symmetry. A lattice regularization with short-range hopping within and between three-site square-lattice cells reproduces the continuum Hamiltonian through quadratic order near the zone center and yields a fifth-order van Hove saddle. A quartic mass yields continuum lower-band Chern numbers $C_-=0,-1,4$. We also derive the full topological phase diagram for the lattice and identify the corresponding chiral edge modes in the strip spectrum. Our work paves the way for realizing arbitrary $C_N$ symmetry in the low-energy bands of periodic lattices and for engineering high-order van Hove singularities by tailoring interorbital hopping.
\end{abstract}
\maketitle

\section{Introduction}
In a periodic crystal, a lattice rotation maps each primitive translation to an integer linear combination of primitive translations. In two and three dimensions, this condition restricts the order of rotational symmetry to $N=1,2,3,4$ or $6$~\cite{Kittel2005}. Quasicrystals admit other rotational orders~\cite{Steurer2008} and provide settings for fivefold symmetry with orbital band inversion~\cite{Huang2021} and for Chern phases~\cite{He2019}. On the other hand, a low-energy continuum Hamiltonian can exhibit symmetries absent from the underlying periodic lattice. This opens the possibility of realizing effective fivefold rotational symmetry near a point in the Brillouin zone. For example, the single-band dispersion $E(\kk)\propto\operatorname{Re}[(k_x+\ii k_y)^5]=k^5\cos(5\theta)$ is invariant under a rotation by $2\pi/5$. Realizing this dispersion near the center of the square-lattice Brillouin zone requires longer-range hopping and suppression of the lower-order terms generated by short-range hopping.

In this work, we construct two-dimensional three-band models that can realize discrete rotational symmetry $C_N$ of arbitrary order. Three-band models provide a natural setting for pseudospin-$1$ physics~\cite{Green2010,Leykam2012,Diebel2016}. In the dice lattice, for example, two linearly dispersing bands meet a flat band at a Dirac point~\cite{Bercioux2009}. The pseudospin structure gives rise to super-Klein tunneling: when the incident energy equals half the height of an electrostatic barrier, transmission is perfect at every angle of incidence~\cite{Urban2011,Fang2016,BetancurOcampo2026}. A three-band model with a quadratic band crossing can exhibit the complementary effect of perfect reflection at every angle, known as super anti-Klein tunneling~\cite{LiuWangYao2024}. Spin-$1$ fermions can also coexist with Dirac fermions~\cite{WangYao2018} or form triply degenerate nodal lines~\cite{LiuWangYao2021}. Three-band models also support nontrivial band topology. An isolated pair of bands forming an orientable real subspace can carry an integer Euler number whose parity determines the second Stiefel--Whitney class~\cite{Bouhon2020,Ahn2019}, as illustrated by the two flat bands of the kagome-3 model~\cite{Peri2021}.

Here we use the three orbital degrees of freedom to realize two angular momentum algebras, one acting as spin $1$ on the three orbitals and the other as spin $1/2$ on an orbital doublet. They share a generator that rotates the two pseudospins through different angles. These angles, together with the momentum windings of the interorbital couplings, determine the rotational symmetry of the Hamiltonian. An orbital rotation through angle $\beta$, generated by $\lambda_2$, advances the phases of the two interorbital couplings by $2\beta$ and $\beta$. If the couplings wind $r$ and $s$ times around the origin in momentum space, their relative phase in the determinant winds $2s-r$ times. This selects the rotational order $N=|2s-r|$ whenever $r\ne2s$.

The order of the rotation also constrains the dispersion near a saddle. An ordinary two-dimensional saddle gives a logarithmic van Hove singularity~\cite{VanHove1953}. Higher-order saddles can instead produce a power-law divergence, as found in models of biased bilayer graphene, moir\'e bands, and multicritical Fermi surfaces~\cite{Shtyk2017,Yuan2019,Efremov2019}. Their classification relates the allowed dispersions to symmetry and to the number of parameters that must be tuned~\cite{YuanFu2020,Chandrasekaran2020}. Spectroscopy has placed bounds on the proximity of a surface band in Sr$_2$RuO$_4$ to a higher-order saddle~\cite{Chandrasekaran2024} and identified a higher-order singularity on a distorted kagome surface of Co$_3$Sn$_2$S$_2$~\cite{Nag2026}. In mirror-symmetric twisted trilayer graphene, threefold rotation and a combined mirror and particle-hole operation constrain a tunable zero-energy singularity~\cite{Guerci2022}. In our models an antiunitary operation reverses the energy of the isolated middle band under a rotation by $\pi/N$. This excludes all terms of degree below $N$ in its expansion about the origin. For each $N\geq3$ we give a model in which the degree-$N$ term is present, yielding $\rho(E)\propto |E|^{2/N-1}$.

We examine the fivefold case in detail. Interorbital couplings linear and quadratic in momentum produce a fifth-order saddle in the middle band, with a density of states that diverges as $\rho(E)\propto |E|^{-3/5}$. The continuum energy spectrum, Berry curvature, and finite-wavevector dielectric function all exhibit fivefold rotational symmetry. Short-range hopping on a square lattice with three sites per unit cell reproduces the continuum Hamiltonian through quadratic order near $\Gamma$ and yields the same fifth-order saddle. We also derive the lattice topological phase diagram and verify the Chern numbers of representative phases from the net chirality of their edge modes.

The paper is arranged as follows. Section~\ref{sec:anyfold} presents the general three-band model and derives the relation between rotational order, saddle dispersion, and density of states. Section~\ref{sec:five_model} specializes the construction to fivefold symmetry. Section~\ref{sec:five_response} examines band geometry and topology, and Sec.~\ref{sec:vhs} derives the fifth-order saddle and its thermodynamic signatures. Section~\ref{sec:dielectric} treats the finite-wavevector dielectric response. Section~\ref{sec:five_lattice} presents the short-range lattice realization, its Chern phase diagram, and its edge spectrum. Section~\ref{sec:summary} summarizes the results.

\section{Three-band models with rotational symmetry of arbitrary order}\label{sec:anyfold}
\subsection{Models}
In the orbital basis $(A,B,C)$ we consider the Hamiltonian
\begin{equation}
H(\kk)=d_3\lambda_3+d_1\lambda_1+M\lambda_2
       +d_5\lambda_5+d_7\lambda_7 .
\label{eq:HN}
\end{equation}
The $\lambda_i$ are the eight Gell-Mann matrices~\cite{GellMann1962}. They obey $\tr(\lambda_i\lambda_j)=2\delta_{ij}$ and are Hermitian, $\lambda_i^\dagger=\lambda_i$. The coefficients $d_a(\kk)$, with $a=1,3,5,7$, are real functions of momentum. The mass $M$ is real and constant unless a momentum dependence is specified. Momentum-dependent couplings to these matrices have also been proposed for ultracold atoms~\cite{Barnett2012}. In the orbital basis, Eq.~\eqref{eq:HN} reads
\begin{equation}
 H=\begin{pmatrix}
 d_3&d_1-\ii M&-\ii d_5\\
 d_1+\ii M&-d_3&-\ii d_7\\
 \ii d_5&\ii d_7&0
 \end{pmatrix}.
 \label{eq:general_matrix}
\end{equation}
The coefficient $d_3$ shifts the $A$ and $B$ orbital energies in opposite directions, while $d_1$ mixes these orbitals. The coefficients $d_5$ and $d_7$ couple $A$ and $B$, respectively, to $C$. To track how each pair transforms under rotation, we write
\[
F(\kk)=d_3(\kk)+\ii d_1(\kk),\qquad
G(\kk)=d_5(\kk)+\ii d_7(\kk).
\]
We use $H[F,G,M]$ for Eq.~\eqref{eq:HN} in this notation and write $z=k_x+\ii k_y=k e^{\ii\theta}$.

Five triples of Gell-Mann matrices close under commutation to give an $\mathfrak{su}(2)$ algebra. Their index sets are
\[
\{1,2,3\},\quad\{1,4,7\},\quad\{1,5,6\},\quad\{2,4,6\},\quad\{2,5,7\}.
\]
Any two sets on this list share one matrix. We choose $\{1,2,3\}$ and $\{2,5,7\}$, which share $\lambda_2$. In units of $\hbar=1$, the normalized triples are $(\lambda_1,\lambda_2,\lambda_3)/2$ and $(\lambda_2,\lambda_5,\lambda_7)$. Their relative normalization follows from the commutators
\begin{align}
[\lambda_1,\lambda_2]&=2\ii\lambda_3
  &&\text{and cyclic permutations of }(1,2,3),\nonumber\\
[\lambda_2,\lambda_5]&=\ii\lambda_7
  &&\text{and cyclic permutations of }(2,5,7).
\label{eq:orbital_algebras}
\end{align}
The first triple has quadratic Casimir $\tfrac14\sum_{a=1}^3\lambda_a^2=\operatorname{diag}(3/4,3/4,0)$, identifying a spin-$1/2$ doublet $(A,B)$ and a singlet $C$. The second has $\lambda_2^2+\lambda_5^2+\lambda_7^2=2I_3$, identifying a spin-$1$ triplet. These are the two inequivalent embeddings of $\mathfrak{su}(2)$ in the fundamental representation of $\mathfrak{su}(3)$, also classified in spin-$1$ atomic systems~\cite{Yukawa2013}. The shared matrix $\lambda_2$ is one spin-$1$ component and twice the corresponding spin-$1/2$ component on the doublet.

Let $R_\beta$ denote an active counterclockwise rotation through angle $\beta$ in two dimensions. The corresponding rotation of the $(A,B)$ orbital pair is
\begin{equation}
U(\beta)=e^{-\ii \beta\lambda_2}=
\begin{pmatrix}\cos \beta&-\sin \beta&0\\ \sin \beta&\cos \beta&0\\0&0&1\end{pmatrix}
=\operatorname{diag}(R_\beta,1).
\label{eq:orbital_generator}
\end{equation}

Write $\lambda_a(\beta)=U(\beta)\lambda_a U(\beta)^\dagger$. Integrating $\partial_\beta\lambda_a(\beta)=-\ii[\lambda_2,\lambda_a(\beta)]$ using Eq.~\eqref{eq:orbital_algebras} gives
\begin{equation}
\begin{aligned}
\lambda_3(\beta)&=\cos(2\beta)\,\lambda_3+\sin(2\beta)\,\lambda_1,\\
\lambda_1(\beta)&=-\sin(2\beta)\,\lambda_3+\cos(2\beta)\,\lambda_1,\\
\lambda_2(\beta)&=\lambda_2 .
\end{aligned}\label{eq:lineartrans}
\end{equation}
For the couplings to orbital $C$, the same commutators give
\begin{equation}
\begin{aligned}
\lambda_5(\beta)&=\cos \beta\,\lambda_5+\sin \beta\,\lambda_7,\\
\lambda_7(\beta)&=-\sin \beta\,\lambda_5+\cos \beta\,\lambda_7 .
\end{aligned}\label{eq:quadratictrans}
\end{equation}
Equations~\eqref{eq:lineartrans} and \eqref{eq:quadratictrans} show that the complex couplings $F$ and $G$ acquire phases $2\beta$ and $\beta$, respectively. Thus
\begin{equation}
U(\beta)H[F,G,M]U(\beta)^\dagger
=H[e^{2\ii \beta}F,e^{\ii \beta}G,M].
\label{eq:weights}
\end{equation}
Take $F(k,\theta)=F(k,0)e^{\ii r\theta}$ and $G(k,\theta)=G(k,0)e^{\ii s\theta}$, with signed integer windings $r,s$. Under a momentum rotation by $\phi$, the phases advance by $r\phi$ and $s\phi$. The second coupling fixes $\beta=s\phi$, and the first then requires $(r-2s)\phi\in2\pi\mathbb Z$. For $r\ne2s$ this gives
\begin{equation}
N=|r-2s|,\qquad \phi_N=2\pi/N,\qquad U_N=U(s\phi_N).
\label{eq:winding_order}
\end{equation}
Here $U_N^N=I$ and $U_NH(\kk)U_N^\dagger=H(R_{\phi_N}\kk)$. To determine the exact order of the rotational symmetry when both couplings are nonzero, we use the two spectral invariants $\mathcal A=\tr H^2/2$ and $\mathcal D=\det H$. Evaluating them from Eq.~\eqref{eq:general_matrix}, as shown in Appendix~\ref{app:spec_coeff}, gives
\begin{align}
\mathcal A &= M^2+|F|^2+|G|^2,\nonumber\\
\mathcal D &= \operatorname{Re}(F^*G^2)
 =\operatorname{Re}[F(k,0)^*G(k,0)^2 e^{\ii(2s-r)\theta}].
\label{eq:winding_det}
\end{align}
As derived in Appendix~\ref{app:spec_cubic}, tracelessness eliminates the quadratic term in $\det(EI-H)$ and gives the characteristic equation
\begin{equation}
E^3-\mathcal A E-\mathcal D=0.\label{eq:cubic}
\end{equation}
For $\mathcal A>0$, set $\psi=\tfrac13\arccos[3\sqrt{3}\,\mathcal D/(2\mathcal A^{3/2})]$. Applying the cosine triple-angle identity, as shown in Appendix~\ref{app:spec_roots}, gives the three real roots
\begin{equation}
E_j=2\sqrt{\frac{\mathcal A}{3}}\,
\cos\!\left(\psi-\frac{2\pi(1-j)}{3}\right),\quad j=+1,0,-1.
\label{eq:general_roots}
\end{equation}
Since $0\leq\psi\leq\pi/3$, $j=+1,0,-1$ labels the upper, middle, and lower bands, with energies $E_+\ge E_0\ge E_-$. For constant $M\ne0$, all three bands are nondegenerate at finite momentum (Appendix~\ref{app:gap}). At any radius where $FG\ne0$, the determinant has fundamental period $2\pi/N$. If $r=2s$, Eq.~\eqref{eq:weights} instead gives continuous rotational covariance. A single surviving coupling also admits continuous covariance for a single angular harmonic.

There is a corresponding selection rule for more general analytic Hamiltonians with the same orbital representation. In a circular basis the eigenvalues of $U_N$ are $e^{2\pi\ii j_\alpha/N}$ with $j_\alpha\in\{s,-s,0\}$. A monomial $z^{p_+}\bar z^{p_-}$ with nonnegative integer powers $p_+,p_-$ in matrix element $H_{\alpha\beta}$ is allowed precisely when
\begin{equation}
p_+-p_-\equiv j_\alpha-j_\beta\pmod N .
\label{eq:general_monomials}
\end{equation}
Hermiticity pairs each off-diagonal term with its conjugate. Matching rotation eigenvalues to momentum powers also underlies the selection rules for multi-Weyl nodes in crystalline semimetals~\cite{Fang2012}. Here the congruence applies to sums of harmonics and allows additional terms, including rotation-invariant scalar dispersions. Equation~\eqref{eq:winding_order} identifies the exact order for the single-winding construction in Eq.~\eqref{eq:HN}.

\subsection{Mirror symmetry}\label{sec:mirrors}
A reflection about a line at angle $\theta_0$ exchanges the momenta at angles $\theta_0+\delta$ and $\theta_0-\delta$. To see how it acts on $H$, first consider an orbital basis in which both couplings are real on that line. Moving through an angle $\pm\delta$ multiplies $F$ by $e^{\pm\ii r\delta}$ and $G$ by $e^{\pm\ii s\delta}$, since each coupling contains one angular harmonic. Thus reflection sends $F$ to $F^*$ and $G$ to $G^*$, while the radial mass $M$ stays fixed.

This action is realized on states by $WK$, where $K$ is complex conjugation and $W=\operatorname{diag}(1,-1,-1)$. To check it, conjugate the matrix in Eq.~\eqref{eq:general_matrix}, then multiply its second and third rows and columns by $-1$. The result is
\begin{equation}
W H[F,G,M]^* W=H[F^*,G^*,M].
\label{eq:mirror_action}
\end{equation}
The operation $WK$ is antiunitary and squares to the identity. Equation~\eqref{eq:mirror_action} therefore gives equal band energies at the two reflected momenta.

The phase of $F^*G^2$ determines the mirror directions. By Eq.~\eqref{eq:weights}, an orbital rotation that removes the phase of $G$ removes twice that phase from $F$. Wherever both couplings are nonzero, they can therefore be made real simultaneously when $F^*G^2$ is real. At fixed radius its phase changes by $(2s-r)\theta$ relative to its value at $\theta=0$. For $N=|2s-r|>0$, the reality condition is satisfied at intervals of $\pi/N$, giving $N$ distinct mirror lines in a half-turn. If the phases of the radial amplitudes are fixed up to a sign, the same lines and orbital bases apply at every radius.

As a concrete example, choose $F=\ii v\bar z$ and $G=wz^2$ with real, nonzero $v,w$. These couplings have windings $r=-1$ and $s=2$, so Eq.~\eqref{eq:winding_order} gives $N=5$. On the $k_y$ axis, $F=vk_y$ and $G=-wk_y^2$ are both real. Reflection about this axis sends $z$ to $-\bar z$ and each coupling to its complex conjugate, as required by Eq.~\eqref{eq:mirror_action}. The five mirror lines are separated by $\pi/5$. Section~\ref{sec:five_model} develops this model in detail.

In general the $N$ reflections and the $C_N$ rotations act on the spectrum as the dihedral group. For an isolated band the Berry curvature also has the same value at reflected momenta because complex conjugation and reflection of the momentum plane each supply one minus sign. Additional couplings allowed by $C_N$ alone can break the mirrors.

\subsection{Explicit constructions for every integer order}
For real nonzero $v,w$, one realization for every $N\ge3$ is $F=wz^{N-2}$ and $G=\ii v\bar z$. This gives
\begin{align}
H_N={}&v(k_x\lambda_7+k_y\lambda_5)+M\lambda_2\nonumber\\
 &+w[\operatorname{Re}(z^{N-2})\lambda_3+\operatorname{Im}(z^{N-2})\lambda_1].
\label{eq:allN_explicit}
\end{align}
Here $r=N-2$, $s=-1$, $U_N=U(-2\pi/N)$, and $\det H_N=-v^2w k^N\cos N\theta$. The quadratic and quartic polynomial pairs give $C_4$ and $C_6$. The choices $z^6$ and $z^8$ give $C_8$ and $C_{10}$, with generator angles $\pi/4$ and $\pi/5$, respectively, in momentum space. The paired real and imaginary parts fix every relative coefficient and sign.

For odd $N\ge3$, another choice is $F=\ii v\bar z$ and $G=wz^s$, with $s=(N-1)/2$. Here $r=-1$, $U_N=U(2\pi s/N)$, and $\det H_N=vw^2 k^N\sin N\theta$. For $N=5$ this choice uses linear and quadratic couplings. Equation~\eqref{eq:allN_explicit} uses linear and cubic couplings for the same order. Section~\ref{sec:five_model} treats the linear and quadratic model.

\begin{table}[tb]
\caption{Representative winding pairs for $N=3$ through $10$. The degree is the order of the first nonzero term of the middle-band energy for the displayed polynomial families with nonzero couplings and $M\ne0$.}
\begin{ruledtabular}
\begin{tabular}{cccc}
$N$ & $(r,s)$ & Degree & DOS exponent\\
\hline
3 &$(-1,1)$&3&$-1/3$\\
4 &$(2,-1)$&4&$-1/2$\\
5 &$(-1,2)$&5&$-3/5$\\
6 &$(4,-1)$&6&$-2/3$\\
7 &$(-1,3)$&7&$-5/7$\\
8 &$(6,-1)$&8&$-3/4$\\
9 &$(-1,4)$&9&$-7/9$\\
10&$(8,-1)$&10&$-4/5$
\end{tabular}
\end{ruledtabular}
\end{table}
The winding rule includes $C_1$ and $C_2$. For instance $F=vz$, $G=w$ gives $C_1$ and generically a linear middle-band dispersion. Equation~\eqref{eq:allN_explicit} at $N=2$ gives $F=w$, $G=\ii v\bar z$ and an ordinary quadratic saddle, with a logarithmic singularity in two dimensions.

\subsection{Spectral symmetry and the order of the saddle}
For the single-winding family at finite $N$, set $\delta=\pi/N$. There is an antiunitary operation $\mathcal S=U(s\delta)K$ satisfying
\begin{align}
\mathcal S H(\kk)\mathcal S^{-1}&=-H(R_\delta\kk),\nonumber\\
\mathcal S^2&=U(s\,2\delta)=U_N .
\label{eq:allN_spectral}
\end{align}
Indeed $-H[F,G,M]^*=H[-F,G,M]$, and $e^{\ii(r-2s)\delta}=-1$ supplies the sign change of $F$. For odd $N$, applying $\mathcal S$ a total of $N$ times gives the spectral particle-hole operation at $-\kk$. In the odd-order family its orbital part is $\operatorname{diag}(1,1,(-1)^s)$ up to an overall phase. For even $N$, rotation by $\pi$ already preserves each band energy. It is the rotation by $\delta$ that exchanges opposite energies for both parities.

The outer bands exchange and the middle band obeys
\begin{equation}
E_0(R_\delta\kk)=-E_0(\kk).
\label{eq:allN_middle}
\end{equation}
For an analytic, isolated middle band, each monomial $z^{p_+}\bar z^{p_-}$ in its energy must satisfy $p_+-p_-\equiv N\pmod{2N}$. Its degree is at least $N$. At degree $N$ only $z^N$ and $\bar z^N$ occur, giving a real dispersion $C k^N\cos(N\theta+\chi)$. This lower bound holds for any perturbation preserving Eq.~\eqref{eq:allN_spectral} and local band isolation. A term $\zeta k^2 I$ illustrates the distinction for $N>2$: it preserves $C_N$ and breaks the spectral relation, allowing a quadratic dispersion.

For the explicit models with $N\ge3$ and $M\ne0$, both couplings vanish at the origin and $\mathcal A(0)=M^2$. The small root of the cubic is $E_0=-\mathcal D/M^2+O(k^{N+2})$. Thus Eq.~\eqref{eq:allN_explicit} gives $C=v^2w/M^2$ with $\chi=0$, and the odd-order family gives $E_0=-(vw^2/M^2)k^N\sin N\theta+O(k^{N+2})$. For general minimal analytic monomials the determinant degree is $|r|+2|s|$, which can exceed $|r-2s|$. Thus $N$ is the lowest degree allowed by symmetry. The saddle has order $N$ when the degree-$N$ coefficient is nonzero, as in the two families above for $v,w\ne0$.

We calculate the density of states and the density response for one copy of the three-band Hamiltonian. For a dispersion proportional to $k^N\cos N\theta$, Shtyk, Goldstein, and Chamon obtained the density of states for general $N>2$ in their Eq.~(6)~\cite{Shtyk2017}. With the amplitude $C\ne0$ fixed by our Hamiltonian, Appendix~\ref{app:dos} recovers their result per unit area,
\begin{equation}
\rho_0(E)\sim
\frac{\sqrt\pi\,\Gamma(\tfrac12-\tfrac1N)}
{4\pi^2 N\,\Gamma(1-\tfrac1N)}
|C|^{-2/N}|E|^{2/N-1}.\label{eq:dosN}
\end{equation}
The radial integral fixes the exponent $2/N-1$. The angular integral fixes the prefactor, which is the same on both sides of the saddle energy.

\subsection{Band geometry under rotations}\label{sec:geometry_rot}
For an isolated band, let $P_j=|u_j\rangle\langle u_j|$. The eigenprojector method expresses the quantum geometry directly in terms of the Hamiltonian~\cite{Graf2021}. For three bands the projector is
\begin{equation}
P_j=\frac{H^2+E_jH+(E_j^2-\mathcal A)I}{3E_j^2-\mathcal A}.
\label{eq:projector}
\end{equation}
We use the Berry connection $A_{j,a}=\ii\langle u_j|\partial_a u_j\rangle$ and curvature
\begin{align}
\Omega_j&=\partial_xA_{j,y}-\partial_yA_{j,x}\nonumber\\
&=\ii\tr\{P_j[\partial_xP_j,\partial_yP_j]\}.
\label{eq:berry}
\end{align}
Equivalently,
\begin{equation}
\Omega_j=-2\operatorname{Im}\sum_{j'\neq j}
\frac{\langle u_j|\partial_xH|u_{j'}\rangle\langle u_{j'}|\partial_yH|u_j\rangle}
{(E_j-E_{j'})^2}.\label{eq:kubo}
\end{equation}
The quantum geometric tensor and metric are
\begin{equation}
Q^{(j)}_{ab}=\langle\partial_a u_j|(1-P_j)|\partial_b u_j\rangle,
\quad g^{(j)}_{ab}=\operatorname{Re}Q^{(j)}_{ab},\label{eq:geometric_tensor}
\end{equation}
with $\Omega_j=-2\operatorname{Im}Q^{(j)}_{xy}$ in this convention~\cite{Xiao2010}.

Under the unitary rotation by $\phi_N=2\pi/N$, the Berry curvature of each isolated band returns to its original value and the quantum metric transforms as a rank-two tensor,
\begin{subequations}
\begin{align}
\Omega_j(R_{\phi_N}\kk)&=\Omega_j(\kk),\label{eq:curvature_rotation}\\
g^{(j)}(R_{\phi_N}\kk)&=R_{\phi_N}g^{(j)}(\kk)R_{\phi_N}^{T}.\label{eq:metric_rotation}
\end{align}
\end{subequations}
Under the half-angle rotation $\delta=\pi/N$, the antiunitary operation of Eq.~\eqref{eq:allN_spectral} exchanges bands $j$ and $-j$ and reverses the curvature,
\begin{equation}
\Omega_j(R_\delta\kk)=-\Omega_{-j}(\kk).\label{eq:curvature_halfstep}
\end{equation}
The middle-band curvature therefore integrates to zero over any domain invariant under $R_\delta$ on which the band is isolated. Appendix~\ref{app:geometry_rot} derives these laws directly from the definitions of the curvature and metric.

\section{The fivefold Hamiltonian and its symmetries}\label{sec:five_model}
We now choose $(r,s)=(-1,2)$. In this model $F=\ii v\bar z$ is linear, $G=wz^2$ is quadratic, and the mass $M$ is constant. This gives
\begin{equation}
\begin{split}
H_5(\kk)={}&v(k_x\lambda_1+k_y\lambda_3)+M\lambda_2\\
&+w[(k_x^2-k_y^2)\lambda_5+2k_xk_y\lambda_7].
\end{split}\label{eq:H5}
\end{equation}
Substitution into Eq.~\eqref{eq:general_matrix} gives
\begin{equation}
H_5=\begin{pmatrix}
vk_y&vk_x-\ii M&-\ii w(k_x^2-k_y^2)\\
vk_x+\ii M&-vk_y&-2\ii w k_xk_y\\
\ii w(k_x^2-k_y^2)&2\ii w k_xk_y&0
\end{pmatrix}.\label{eq:matrix}
\end{equation}
Here $v$ has units of energy times length, $M$ of energy, and $w$ of energy times length squared. No real-space orbital positions are assumed in the continuum description.

\subsection{Exact fivefold covariance}
Let $\phi=2\pi/5$ be the counterclockwise momentum rotation angle. Since $G=wz^2$ has winding $s=2$, Eq.~\eqref{eq:winding_order} gives the orbital generator
\begin{equation}
U_5=U(2\phi)=
\begin{pmatrix}
\cos(2\phi)&-\sin(2\phi)&0\\
\sin(2\phi)& \cos(2\phi)&0\\
0&0&1
\end{pmatrix}.\label{eq:U5}
\end{equation}
Under this generator, Eqs.~\eqref{eq:lineartrans} and \eqref{eq:quadratictrans} send $F$ to $e^{4\ii\phi}F$ and $G$ to $e^{2\ii\phi}G$, and leave the mass $M\lambda_2$ invariant. Since $5\phi=2\pi$, the first phase equals $e^{-\ii\phi}$. These are precisely the phases acquired by $F=\ii v\bar z$ and $G=wz^2$ under $z\mapsto e^{\ii\phi}z$. Hence
\begin{equation}
U_5H_5(\kk)U_5^\dagger=H_5(R_\phi\kk),\qquad U_5^5=I_3.\label{eq:covariance}
\end{equation}

\begin{figure*}[!t]
\includegraphics[width=.96\textwidth]{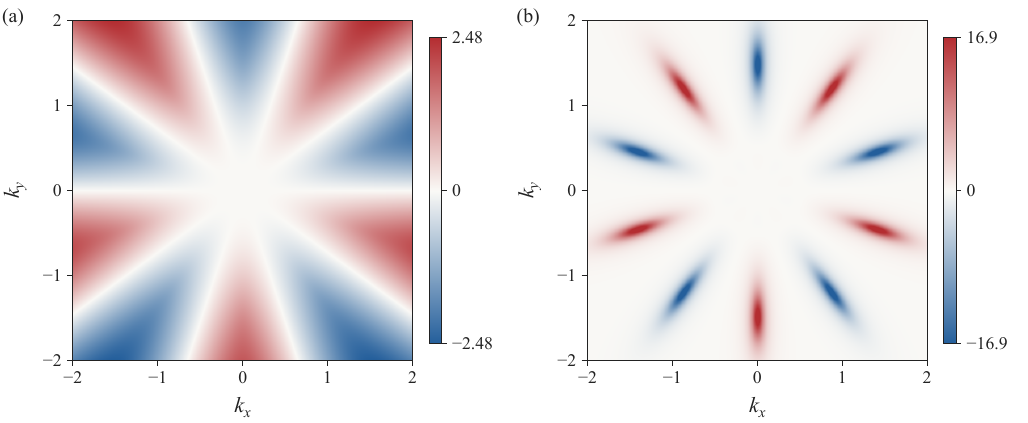}
\caption{Momentum-resolved properties of the fivefold Hamiltonian Eq.~\eqref{eq:H5}. (a) Middle-band energy $E_0$. (b) Middle-band Berry curvature $\Omega_0$. Parameters are $v=w=1$ and $M=0.4$ in chosen energy and momentum units.}
\label{fig:geometry}
\end{figure*}

\subsection{Spectrum and discrete rotational anisotropy}
Writing $k_x+\ii k_y=k e^{\ii\theta}$, the invariants are
\begin{align}
\mathcal A(k)&=\tfrac12\tr H_5^2=M^2+v^2k^2+w^2k^4,\nonumber\\
\mathcal D(k,\theta)&=\det H_5=vw^2k^5\sin5\theta.
\label{eq:invariants}
\end{align}
Inserting Eq.~\eqref{eq:invariants} into Eq.~\eqref{eq:general_roots} gives the fivefold dispersion at every momentum. All angular dependence enters through $\sin5\theta$. At $\kk=0$, the energies in ascending order are $(-|M|,0,|M|)$.

For constant $M\neq0$, the three bands are nondegenerate at every finite momentum. A proof applicable also to the periodic model is given in Appendix~\ref{app:gap}. This is a statement about direct band separation, not necessarily an indirect gap at a common chemical potential.

\subsection{Spectral particle-hole constraint}
Equation~\eqref{eq:H5} also obeys
\begin{equation}
H_5^*(-\kk)=-H_5(\kk).\label{eq:ph}
\end{equation}
Thus the antiunitary spectral operation $\mathcal C=K$ exchanges the upper and lower bands and maps the middle band to itself:
\begin{equation}
E_\pm(-\kk)=-E_\mp(\kk),\qquad E_0(-\kk)=-E_0(\kk).
\label{eq:energyPH}
\end{equation}
This particle--hole relation is a spectral symmetry of the number-conserving single-particle Hamiltonian and holds without invoking a Bogoliubov--de Gennes description of superconductivity. Here $\mathcal C=K$ is the orbital action of $\mathcal S^5$ from Eq.~\eqref{eq:allN_spectral}. Section~\ref{sec:vhs} gives the resulting middle-band dispersion.

For the reflection about the $k_y$ axis derived in Sec.~\ref{sec:mirrors}, Eq.~\eqref{eq:mirror_action} reads
\begin{equation}
W H_5(k_x,k_y)^*W=H_5(-k_x,k_y),\quad
W=\operatorname{diag}(1,-1,-1).
\end{equation}
Combining this reflection with Eq.~\eqref{eq:energyPH} gives $E_0(k_x,-k_y)=-E_0(k_x,k_y)$, so the middle-band energy vanishes on the $k_x$ axis. Fig.~\ref{fig:geometry}(a) shows the five symmetry-related nodal lines. The energy changes sign after a rotation by $\pi/5$ and repeats after $2\pi/5$.

The radial mass regularization below preserves this relation. Complex conjugation and orientation reversal contribute opposite signs to the Berry-curvature transformation, so this symmetry does not require the Chern number to vanish. For generic $vw\neq0$, ordinary time reversal and inversion are excluded by the odd determinant in Eq.~\eqref{eq:invariants}.

\section{Band geometry and topology of the fivefold model}\label{sec:five_response}
\subsection{Berry curvature and quantum metric}
For the fivefold model, Eqs.~\eqref{eq:curvature_rotation} and~\eqref{eq:metric_rotation} of Sec.~\ref{sec:geometry_rot} apply to a rotation by $2\pi/5$. At fixed $k$, the Berry curvature can vary with angle and repeats under this rotation, as do the trace and determinant of the metric. Individual Cartesian components of the metric mix under the rotation.

Equation~\eqref{eq:curvature_halfstep} gives $\Omega_0(k,\theta+\pi/5)=-\Omega_0(k,\theta)$. Applying the same relation five times gives the curvature at opposite momenta,
\begin{equation}
\Omega_0(-\kk)=-\Omega_0(\kk),\qquad
\Omega_+(-\kk)=-\Omega_- (\kk).\label{eq:berryPH}
\end{equation}
Fig.~\ref{fig:geometry}(b) shows the signed middle-band curvature calculated from Eq.~\eqref{eq:kubo}. Positive and negative regions exchange under a rotation by $\pi/5$, so the absolute curvature repeats at that angle. Section~\ref{sec:five_lattice} compares the continuum curvature with its square-lattice counterpart across the Brillouin zone.

\subsection{Continuum Berry flux and its large-momentum dependence}
For the polynomial Hamiltonian treated on the entire plane, define
\begin{equation}
\widetilde C_j=\frac{1}{2\pi}\int_{\mathbb R^2}\Omega_j(\kk)\dd^2k.
\end{equation}
For $M,w\neq0$ and any finite $v$,
\begin{equation}
(\widetilde C_-,\widetilde C_0,\widetilde C_+)
=(2\sgn M,0,-2\sgn M).\label{eq:unregflux}
\end{equation}
An analytic derivation and numerical checks are given in Appendix~\ref{app:flux}. These integer-valued integrals are not automatically the Chern numbers of every lattice completion. At large $k$, the leading Hamiltonian is $wk^2(\cos2\theta\lambda_5+\sin2\theta\lambda_7)$. The limiting band projectors depend on the polar angle $\theta$. A direction-independent one-point compactification is therefore unavailable. The importance of the large-momentum completion is a general issue in continuum topology~\cite{Tauber2020}. For example, setting $w=0$ while keeping $v,M\neq0$ changes the integrals to $(-\sgn M/2,0,+\sgn M/2)$ without a finite-momentum gap closing; the asymptotic Hamiltonian has changed.

\subsection{A specified regularization and its Chern phase diagram}
A momentum-dependent mass can fix the band eigenspaces at infinity in a continuum Dirac model~\cite{Ryu2010}. Here the orbital couplings grow as fast as $k^2$, so we choose a quartic mass that dominates them and define
\begin{equation}
H_{\mathrm{reg}}(\kk)=H_5(\kk)\big|_{M\to M(k)},\qquad M(k)=M_0-Bk^4.
\label{eq:reg}
\end{equation}
Here $M_0=M(0)$, and the positive coefficient $B$ has units of energy times length to the fourth power. This term preserves $C_5$ and Eq.~\eqref{eq:ph}, and does not alter the expansion through quadratic order. At infinity, $H_{\mathrm{reg}}/k^4\to-B\lambda_2$, so the three spectral projectors approach direction-independent limits. The corresponding curvature integrals are well-defined Chern numbers on the compactified momentum plane.

For $v,w\neq0$, let
\begin{equation}
M_c=\frac{4Bv^4}{w^4}.\label{eq:nc}
\end{equation}
The band Chern diagram is
\begin{equation}
(C_-,C_0,C_+)=
\begin{cases}
(0,0,0),&M_0<0,\\
(-1,0,+1),&0<M_0<M_c,\\
(+4,0,-4),&M_0>M_c.
\end{cases}\label{eq:chernphases}
\end{equation}
The first boundary is a three-band touching at $M_0=0$, $\kk=0$. The second occurs at
\begin{equation}
k_*=\sqrt2\,|v/w|,\quad M_0=M_c,\quad\sin5\theta=\pm1.
\label{eq:finiteclosings}
\end{equation}
There are five touchings in each adjacent-band gap. Their combined transfer changes the lower-band Chern number by $+5$ and the upper-band value by $-5$, while the middle-band Chern number remains zero. The derivation by gap-preserving deformations is provided in Appendix~\ref{app:regproof}.

\section{Fifth-order saddle and its thermodynamic signatures}\label{sec:vhs}
For $M\neq0$, the middle band is analytic near the origin. Substituting a small root into Eq.~\eqref{eq:cubic} gives
\begin{equation}
E_0(\kk)=-\frac{vw^2}{M^2}k^5\sin5\theta+O(k^7).
\label{eq:saddle5}
\end{equation}
Equivalently, the leading polynomial is
\begin{equation}
E_0=-\frac{vw^2}{M^2}(5k_x^4k_y-10k_x^2k_y^3+k_y^5)+O(k^7).
\end{equation}
Its zero-energy contours contain ten rays with alternating positive- and negative-energy sectors. The dispersion is a fifth-order saddle, even though the matrix Hamiltonian contains only linear and quadratic momentum couplings. The coefficient vanishes if $v=0$ or $w=0$; in either of these special limits the original model has an exactly flat middle band. A related lattice setting is the three-sublattice kagome model, where tuning complex hoppings produces higher-order saddles in topological bands and changes the anomalous Hall response~\cite{Wang2025}.

For $N=5$, expand the isolated middle-band energy in the same monomials $z^{p_+}\bar z^{p_-}$ as in Eq.~\eqref{eq:general_monomials}. Rotation invariance requires $p_+-p_-$ to be a multiple of five, while Eq.~\eqref{eq:energyPH} requires $p_++p_-$ to be odd. The smallest allowed degree is five, with the real combination
\begin{equation}
E_0^{(5)}=C k^5\cos(5\theta+\chi).
\end{equation}
Generic perturbations preserving both symmetries can rotate this pattern and change its amplitude, but cannot introduce a lower-degree dispersion as long as the middle band remains isolated near the origin. The coefficient can vanish at a special tuning, leading to still higher order. By contrast, the rotationally invariant perturbation $\zeta k^2 I$ violates the spectral particle-hole symmetry and replaces the leading saddle with a quadratic term.

Inserting $N=5$ and $|C|=|vw^2/M^2|$ from Eq.~\eqref{eq:saddle5} into Eq.~\eqref{eq:dosN} gives the fivefold singularity below. Its prefactor is evaluated in Appendix~\ref{app:dos}, Eq.~\eqref{eq:dos5_prefactor}.
\begin{equation}
\rho_0(E)=\int_{\mathrm{patch}}\frac{\dd^2k}{(2\pi)^2}\delta(E-E_0(\kk))
\propto |E|^{-3/5}.\label{eq:dos5}
\end{equation}
Equation~\eqref{eq:dos5} gives the local contribution of the saddle. At particle-hole-symmetric filling, $\mu=0$ at all temperatures. Differentiating the particle and energy densities with respect to $\mu$ and $T$, respectively, gives the saddle contributions to the electronic compressibility and heat capacity per unit area,
\[
\begin{aligned}
\left(\frac{\partial n}{\partial\mu}\right)_{\!T}^{\rm sing}
  &=\int \dd E\,\rho_0(E)[-f'(E)],\\
c_V^{\rm sing}
  &=\frac{1}{T}\int \dd E\,E^2\rho_0(E)[-f'(E)],
\end{aligned}
\]
where $f$ is the Fermi function and $\partial_T f=-(E/T)f'(E)$ at $\mu=0$. Setting $x=E/(k_BT)$ gives $[-f'(E)]\dd E=\dd x/[4\cosh^2(x/2)]$. The factor $|E|^{-3/5}$ then gives a compressibility proportional to $T^{-3/5}$. The extra weight $E^2/T=k_B^2Tx^2$ gives $c_V^{\rm sing}\propto T^{2/5}$. These low-temperature laws apply to the clean, noninteracting saddle. Broadening, symmetry breaking, or interaction-driven order can cut off the singularity. Instabilities of an isolated cubic saddle have been analyzed in Ref.~\cite{Aksoy2023}.

Section~\ref{sec:lattice_dos} tests both the exponent and the prefactor against the periodic lattice dispersion. The lattice also permits a separate comparison between the contribution from the zone center and the full density of states.

\section{Finite-wavevector dielectric response}\label{sec:dielectric}
A density probe with wavevector $\qq$ couples states at $\kk$ and $\kk+\qq$. The squared overlap of their orbital wave functions sets the weight of each transition in the density response. At any frequency a rotation of the probe by $2\pi/5$ leaves the longitudinal response invariant. In static equilibrium the probe directions $\qq$ and $-\qq$ are equivalent, which reduces the angular period to $\pi/5$.

\subsection{Density response and screening}
Consider the continuum orbital basis of Eq.~\eqref{eq:H5}. For co-located orbitals the transition amplitude reduces to the Bloch-state overlap $\mathcal O_{jj'}(\kk,\qq)=\langle u_j(\kk)|u_{j'}(\kk+\qq)\rangle$. Write $E=E_j(\kk)$ and $E'=E_{j'}(\kk+\qq)$. In the retarded density commutator~\cite{Kubo1957}, each transition carries the phase $e^{\ii(E-E')t/\hbar}$ and the occupation difference $f_\mu(E)-f_\mu(E')$, where $f_\mu$ is the Fermi function. Fourier transformation over $t>0$ then gives the polarizability per unit area~\cite{Adler1962,Wiser1963,Wunsch2006},
\begin{equation}
\begin{split}
\Pi_0(\qq,\omega)
&=\sum_{j,j'}\int\frac{\dd^2k}{(2\pi)^2}\,|\mathcal O_{jj'}(\kk,\qq)|^2\\
&\qquad\times\frac{f_\mu(E)-f_\mu(E')}{\hbar\omega+E-E'+\ii0^+}.
\end{split}\label{eq:lindhard}
\end{equation}
In the random phase approximation the induced density $\delta n=\Pi_0 U_{\rm tot}$ contributes a Hartree term to the total potential energy, $U_{\rm tot}=U_{\rm ext}+V(q)\delta n$. The longitudinal dielectric function is therefore
\begin{equation}
\varepsilon(\qq,\omega)=\frac{U_{\rm ext}}{U_{\rm tot}}
=1-V(q)\Pi_0(\qq,\omega),\qquad q=|\qq|.
\label{eq:dielectric}
\end{equation}
We take $V(q)=2\pi\alpha/q$ for the two-dimensional Coulomb interaction, with the background dielectric constant absorbed into $\alpha$~\cite{Stern1967}. Transitions involving the middle band also enter the polarizability of the pseudospin-one dice lattice, where that band is flat~\cite{Malcolm2016}. Here the middle band disperses, and Eq.~\eqref{eq:lindhard} includes all nine band pairs.

\subsection{Rotational symmetry of static screening}
For $R=R_{2\pi/5}$, Eq.~\eqref{eq:covariance} maps both states in $\mathcal O_{jj'}$ by the same unitary $U_5$. Their phases disappear from $|\mathcal O_{jj'}|^2$, and their energies are invariant. Rotating the integration variable in Eq.~\eqref{eq:lindhard} therefore gives, for a rotation-invariant domain and regulator,
\begin{equation}
\Pi_0(R\qq,\omega)=\Pi_0(\qq,\omega),\quad
\varepsilon(R\qq,\omega)=\varepsilon(\qq,\omega).
\label{eq:screenC5}
\end{equation}
At finite $q$ this permits angular anisotropy. For a local in-plane dielectric tensor, $C_5$ requires its symmetric part to be proportional to $\delta_{ab}$ and allows an antisymmetric Hall component.

\begin{figure}[!t]
\centering
\includegraphics[width=\columnwidth]{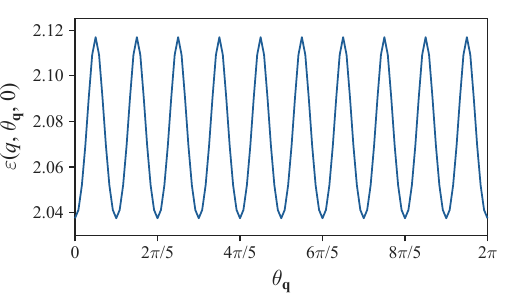}
\caption{Static longitudinal dielectric function as a function of the probe angle $\theta_{\qq}$ for $q=1.2$, $v=w=\alpha=1$, $M=0.4$, $\mu=0$, and $k_BT=0.03$. The smooth momentum cutoff has scale $\Lambda=3$ in the chosen units.}
\label{fig:dielectric}
\end{figure}

At $\omega=0$, $q>0$, and $T>0$, the energy factor becomes a real divided difference,
\begin{equation}
D_{T,\mu}(E,E')=
\begin{cases}
[f_\mu(E)-f_\mu(E')]/(E-E'),&E\ne E',\\
f'_\mu(E),&E=E'.
\end{cases}
\label{eq:static_difference}
\end{equation}
Exchanging the two states reverses the probe momentum, conjugates the overlap, and leaves $D_{T,\mu}$ unchanged. A regulator symmetric in the initial and final momenta consequently gives
\begin{equation}
\Pi_0(-\qq,0)=\Pi_0(\qq,0)\in\mathbb R .
\label{eq:staticeven}
\end{equation}
This exchange uses equilibrium occupations and holds even when time-reversal symmetry is broken. Write $\theta_{\qq}$ for the angle of $\qq$ from the positive $x$ axis. A reversal followed by two inverse $C_5$ rotations changes $\theta_{\qq}$ by $\pi-2(2\pi/5)=\pi/5$. Thus at any chemical potential
\begin{equation}
\varepsilon(q,\theta_{\qq}+\pi/5,0)=\varepsilon(q,\theta_{\qq},0).
\label{eq:staticC10}
\end{equation}
Only angular Fourier indices divisible by ten can occur. Fig.~\ref{fig:dielectric} shows ten maxima as the probe makes one full turn, with neighboring maxima separated by $\pi/5$.

For the general $C_N$ model this exchange gives at least $C_{2N}$ static symmetry for odd $N$. For even $N$, reversal already belongs to $C_N$. The spectral operation of Eq.~\eqref{eq:allN_spectral} supplies an additional relation for either parity. A rotation by $\delta=\pi/N$ negates both energies and preserves the squared overlap. Write $\varepsilon_\mu(\qq,\omega)$ for the dielectric function of Eq.~\eqref{eq:dielectric} evaluated at chemical potential $\mu$. Since $f_\mu(-E)=1-f_{-\mu}(E)$, a regulator invariant under $R_\delta$ gives
\begin{equation}
\varepsilon_\mu(R_\delta\qq,0)=\varepsilon_{-\mu}(\qq,0).
\label{eq:screen_halfstep}
\end{equation}
Thus a rotation by $\pi/N$ relates measurements at opposite chemical potentials. At $\mu=0$ it gives $C_{2N}$ static symmetry for even $N$ as well.

\section{Periodic lattice realization of the fivefold continuum model}\label{sec:five_lattice}
\subsection{Square-lattice regularization}
We set the square-lattice spacing to one. Each unit cell contains three sites $A,B,C$, and the Brillouin zone is $[-\pi,\pi)^2$. We use the cell Fourier convention, in which a hopping matrix from cell $\RR+\delta$ to cell $\RR$ enters the Bloch Hamiltonian with phase $e^{\ii\kk\cdot\delta}$. The lattice model is
\begin{equation}
\begin{split}
H_{\mathrm{sq}}={}&v(\sin k_x\,\lambda_1+\sin k_y\,\lambda_3)+M\lambda_2\\
&+2w[(\cos k_y-\cos k_x)\lambda_5\\
&\hspace{23mm}+\sin k_x\sin k_y\,\lambda_7].
\end{split}\label{eq:square}
\end{equation}
It agrees with Eq.~\eqref{eq:H5} through degree two in momentum. The spectral particle-hole relation holds throughout the zone.

\begin{figure}[!t]
\centering
\includegraphics[width=.85\columnwidth]{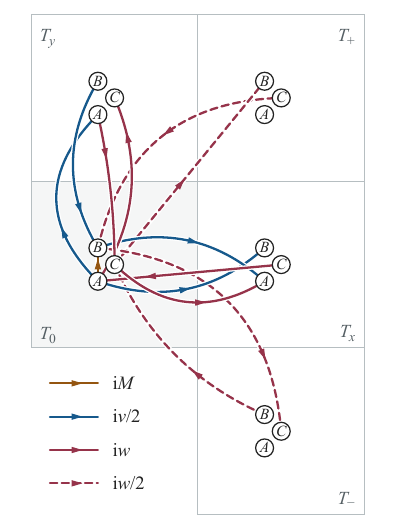}
\caption{Independent hoppings of the three-site square lattice at constant $M$. The shaded reference cell contains the intracell $A$--$B$ bond. Its four neighbors at $\hat x$, $\hat y$, $\hat x+\hat y$, and $\hat x-\hat y$ correspond to $T_x,T_y,T_+,T_-$ in Eqs.~\eqref{eq:axial_hopping} and \eqref{eq:hoppings}. Each arrow gives the direction for the amplitude in the key. Translation and Hermitian conjugation generate the remaining bonds.}
\label{fig:lattice}
\end{figure}

For cell $\RR$, define $\mathbf c_\RR=(c_A,c_B,c_C)^T$, where $c_A,c_B,c_C$ annihilate particles on its three sites. The real-space Hamiltonian is
\begin{equation}
\widehat H=\sum_\RR\mathbf c_\RR^\dagger T_0\mathbf c_\RR
+\sum_{\RR,\delta}\left(\mathbf c_\RR^\dagger T_\delta\mathbf c_{\RR+\delta}+\hc\right).
\end{equation}
The four displacements are $\hat x,\hat y,\hat x+\hat y,\hat x-\hat y$. In this order their hopping matrices are $T_x,T_y,T_+,T_-$. The intracell matrix is
\begin{equation}
T_0=M\lambda_2=\begin{pmatrix}0&-\ii M&0\\\ii M&0&0\\0&0&0\end{pmatrix}.
\label{eq:cell_hopping}
\end{equation}
The intercell matrices are
\begin{equation}
\begin{aligned}
T_x&=\begin{pmatrix}0&-\ii v/2&\ii w\\-\ii v/2&0&0\\-\ii w&0&0\end{pmatrix},\\
T_y&=\begin{pmatrix}-\ii v/2&0&-\ii w\\0&\ii v/2&0\\\ii w&0&0\end{pmatrix},
\end{aligned}
\label{eq:axial_hopping}
\end{equation}
\begin{equation}
T_+=\begin{pmatrix}0&0&0\\0&0&\ii w/2\\0&-\ii w/2&0\end{pmatrix},\quad
T_-=-T_+.
\label{eq:hoppings}
\end{equation}
The entry $(T_\delta)_{\alpha\beta}$ multiplies $c_{\RR\alpha}^\dagger c_{\RR+\delta,\beta}$ and is the amplitude for the hop $\beta_{\RR+\delta}\to\alpha_\RR$. Fig.~\ref{fig:lattice} shows one representative of each independent hopping. The reverse hopping obeys $T_{-\delta}=T_\delta^\dagger$. There is one intracell $A$--$B$ bond. The vertical terms include same-sublattice $A$--$A$ and $B$--$B$ hopping.

\begin{figure*}[!t]
\centering
\includegraphics[width=.96\textwidth]{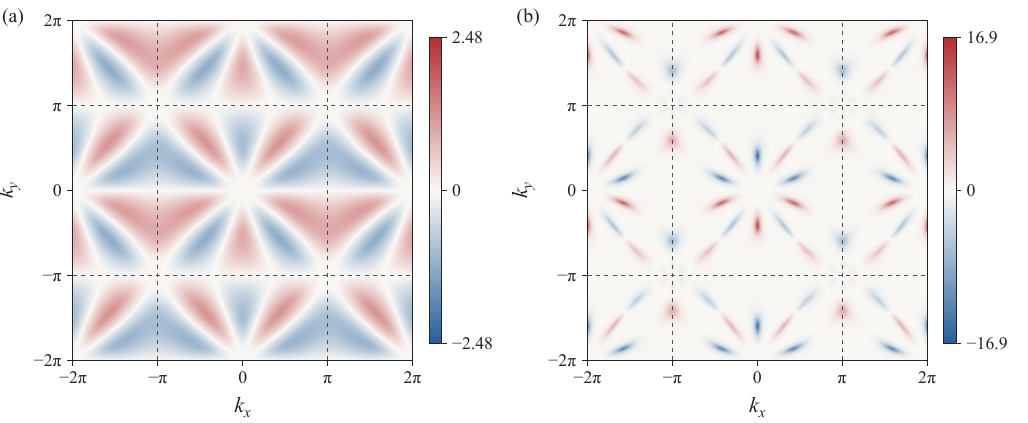}
\caption{Repeated-zone view of the constant-mass square-lattice model in Eq.~\eqref{eq:square}. (a) Middle-band energy $E_0$. (b) Middle-band Berry curvature $\Omega_0$. Parameters ($v=w=1$, $M=0.4$) and color scales match Fig.~\ref{fig:geometry}.}
\label{fig:lattice_geometry}
\end{figure*}

The short-range hoppings in Fig.~\ref{fig:lattice} give the repeated-zone maps in Fig.~\ref{fig:lattice_geometry}. Fig.~\ref{fig:lattice_geometry}(a) shows the fivefold pattern emerging near $\Gamma$, where the middle-band energy has the same leading $k^5\sin(5\theta)$ dependence as in Fig.~\ref{fig:geometry}(a). Near $\Gamma$, the middle-band Berry curvature of the lattice model exhibits approximate fivefold rotational symmetry, as shown in Fig.~\ref{fig:lattice_geometry}(b). Both maps join smoothly across opposite edges of the first Brillouin zone and repeat under translation by $(2\pi,0)$ or $(0,2\pi)$. This comparison identifies where the emergent fivefold pattern gives way to the periodic structure of the lattice bands.

\begin{figure*}[!t]
\centering
\includegraphics[width=\textwidth]{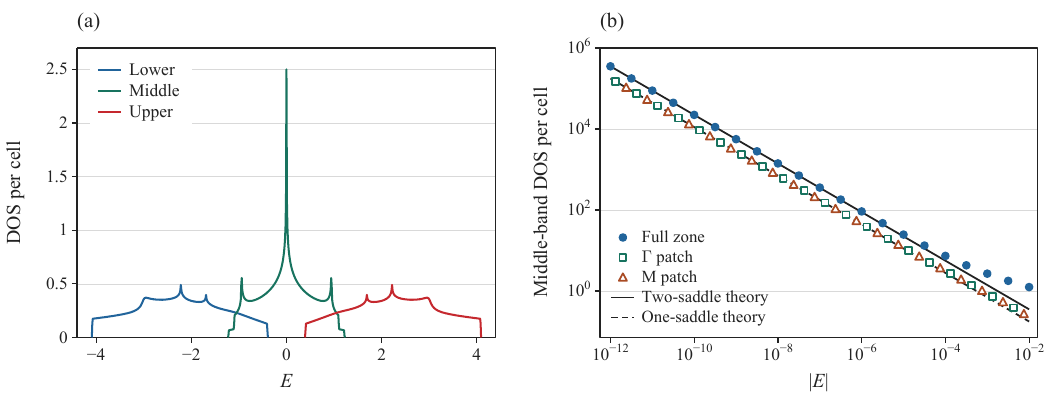}
\caption{Density of states of the three-site square lattice per cell at $v=w=1$ and $M=0.4$. (a) Full-zone density of states for each band. (b) Fifth-order divergence near zero energy. Numerical integration over the full zone and over disks about $\Gamma$ and $\mathrm M$ is compared with the analytical asymptotes for two saddles and one saddle from Eqs.~\eqref{eq:lattice_dos_total} and \eqref{eq:dos5_prefactor}.}
\label{fig:lattice_dos}
\end{figure*}

\subsection{Numerical density of states}\label{sec:lattice_dos}
For the constant-mass Hamiltonian in Eq.~\eqref{eq:square}, the density of states per unit area is
\begin{equation}
\rho_{\rm sq}(E)=\sum_{j=-,0,+}\int_{\rm BZ}
 \frac{\dd^2k}{(2\pi)^2}\,\delta\!\left(E-E_j(\kk)\right).
\end{equation}
The $A,B$ principal block has eigenvalues $\pm\sqrt{M^2+v^2(\sin^2k_x+\sin^2k_y)}$. Eigenvalue interlacing therefore confines the contribution at $|E|<|M|$ to the middle band, on both sides of the saddle energy.

In addition to the saddle at $\Gamma$, the lattice has a fifth-order saddle at the zone corner $\mathbf k_{\mathrm M}=(\pi,\pi)$. The four corners of the square zone represent this single point on the Brillouin torus. Let $(p,\theta)$ be polar coordinates for momentum $\mathbf p$ measured from either saddle. Expansion of the exact middle eigenvalue gives
\begin{align}
 E_0(\mathbf p)&=-\frac{vw^2}{M^2}\,p^5\sin(5\theta)+O(p^7),\nonumber\\
 E_0(\mathbf k_{\mathrm M}+\mathbf p)&=-\frac{vw^2}{M^2}\,p^5\sin(3\theta)+O(p^7).
 \label{eq:lattice_dos_saddles}
\end{align}
Under translation by $\mathbf k_{\mathrm M}$, the coefficients of $\lambda_1,\lambda_3,\lambda_5$ change sign, while that of $\lambda_7$ retains its sign. In the determinant this changes the angular factor from $\sin(5\theta)$ to $\sin(3\theta)$. The radial power fixes the exponent $-3/5$ at both points. The angular integral in Eq.~\eqref{eq:dos_angular} covers an integer number of periods in either case, so the two prefactors also agree. Writing $A_5$ for the coefficient in Eq.~\eqref{eq:dos5_prefactor}, we obtain
\begin{equation}
\rho_{\rm sq}(E)\sim 2A_5 |E|^{-3/5}.
\label{eq:lattice_dos_total}
\end{equation}
Two ordinary saddles at $(\pm\pi/3,\pi)$ give subleading logarithmic singularities (Appendix~\ref{app:dos}). The factor of two in Eq.~\eqref{eq:lattice_dos_total} is specific to this lattice completion.

Fig.~\ref{fig:lattice_dos} compares the lattice DOS with Eq.~\eqref{eq:lattice_dos_total} for $v=w=1$ and $M=0.4$. Over the interval $10^{-12}\le |E|\le10^{-8}$, the fitted log--log slope is $-0.60$, in agreement with $-3/5$. Each of the two saddle regions accounts for half of the leading full-zone divergence.

\subsection{Band topology on the square lattice}\label{sec:lattice_chern}
For every constant $M\neq0$, the band Chern numbers of Eq.~\eqref{eq:square} are all zero. Scaling $v,w$ continuously to zero leaves all direct band gaps open by the argument in Appendix~\ref{app:gap}. The endpoint is the momentum-independent matrix $M\lambda_2$. For comparison, the unregularized continuum model with $w\ne0$ gives a normalized lower-band flux of $2\sgn M$ on the momentum plane [Eq.~\eqref{eq:unregflux}]. Its limiting band projectors depend on the polar angle $\theta$. Agreement through quadratic order near $\Gamma$ fixes the leading terms of the lattice Hamiltonian, while the lattice Chern numbers depend on the eigenstates over the entire Brillouin zone.

We now replace the constant mass by the periodic counterpart of the quartic continuum mass, with $B>0$,
\begin{equation}
M(\kk)=M_0-B\left[2(2-\cos k_x-\cos k_y)\right]^2.
\label{eq:latticemass}
\end{equation}
The bracket approaches $k^2$ near $\Gamma$. Elsewhere its square ranges up to $64$ at the zone corner. Consequently $M(\kk)$ has a uniform sign for $M_0/B<0$ or $M_0/B>64$. Both exterior regions deform to the atomic limit and have zero band Chern numbers. At the endpoints $0$ and $64$ all three bands touch at $\Gamma$ and $\mathrm M$, respectively.

\begin{figure}[!t]
\centering
\includegraphics[width=\columnwidth]{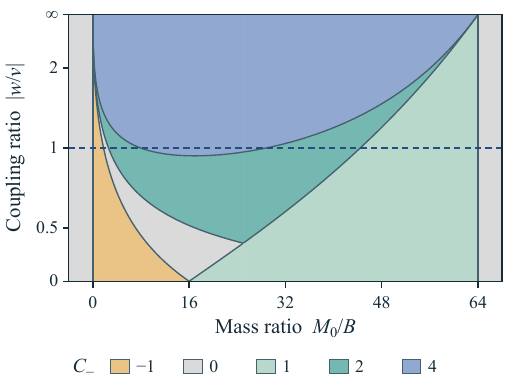}
\caption{Full Brillouin-zone Chern phase diagram of the square lattice with the mass in Eq.~\eqref{eq:latticemass}. Color gives the lower-band Chern number $C_-$. The gray wedge and the two gray outer strips all have $(C_-,C_0,C_+)=(0,0,0)$. In every gapped region $C_0=0$ and $C_+=-C_-$. Solid curves mark direct gap closings. The dashed line marks equal coupling magnitudes, $|w/v|=1$. The vertical coordinate is $w^2/(v^2+w^2)$, with ticks labeled by $|w/v|$.}
\label{fig:lattice_phase}
\end{figure}

Fig.~\ref{fig:lattice_phase} gives the full diagram in the two ratios $M_0/B$ and $|w/v|$. The even mass preserves $H^*(-\kk)=-H(\kk)$, so the ordered Chern numbers have the form $(C_-,0,-C_-)$. The additional boundaries arise at finite momenta where
\begin{equation}
 M(\kk)=0,\quad |G|^2=2|F|^2,\quad \operatorname{Im}(F^*G^2)=0 .
\label{eq:lattice_closing}
\end{equation}
Here $F=v(\sin k_y+\ii\sin k_x)$ and $G=2w(\cos k_y-\cos k_x+\ii\sin k_x\sin k_y)$ are the couplings of Eq.~\eqref{eq:square}. Appendix~\ref{app:lattice_chern} solves Eq.~\eqref{eq:lattice_closing} throughout the zone and counts the Chern transfer at each touching.

Along the dashed line in Fig.~\ref{fig:lattice_phase}, the direct gaps close at $M_0/B=0$, $16/9$, $2.60$, $7.92$, $28.85$, $400/9$, and $64$ (decimal values rounded). As $M_0/B$ increases from zero, the square lattice splits the continuum transition from $C_-=-1$ to $+4$ into three jumps, $+1,+2,+2$. At larger mass the lattice returns to the atomic phase through regions with $C_-=2$ and $1$. The splitting is allowed because the square lattice realizes the fivefold rotation only near $\Gamma$. An independent Berry-flux calculation using the periodic plaquette method of Fukui, Hatsugai and Suzuki~\cite{Fukui2005} reproduces the Chern numbers in all eight gapped intervals along $|w/v|=1$.

\subsection{Boundary spectrum and insulating gaps}\label{sec:lattice_edges}
To identify the chiral edge modes in the strip spectrum, we first locate an energy interval free of bulk states. With one band filled, this interval extends from the maximum of the lower band to the minimum of the middle band, both taken over the full Brillouin zone. For $v=w=1$ and $B=0.2$, the interval is approximately $(-1.49,-1.39)$ at $M_0=3$ and $(-0.70,-0.35)$ at $M_0=11$. These two parameter choices therefore realize insulating phases with lower-band Chern numbers $C_-=4$ and $C_-=1$, respectively.

\begin{figure*}[!t]
\centering
\includegraphics[width=\textwidth]{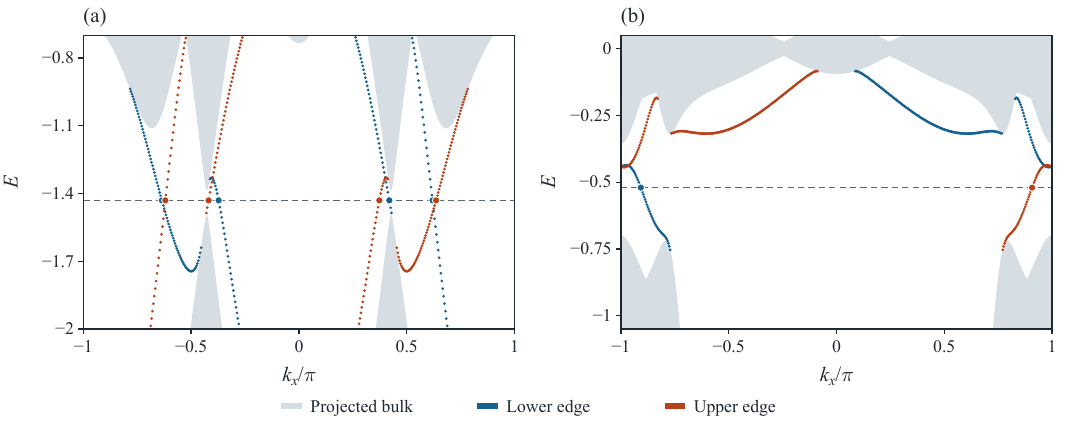}
\caption{Edge spectra of a hard-wall strip with $v=w=1$, $B=0.2$, and 96 cells across $y$. (a) $M_0=3$ and $C_-=4$. (b) $M_0=11$ and $C_-=1$. Gray shading gives the projected bulk bands. Blue and red mark states at the lower ($y=1$) and upper ($y=96$) edges, respectively, identified by the difference in their probabilities in the ten outermost rows on each side. Dots on the dashed lines mark crossings at $E=-1.43$ in (a) and $E=-0.52$ in (b).}
\label{fig:lattice_edges}
\end{figure*}

With $k_x$ periodic, we retain the row hoppings along $y$ only when both endpoints lie in the strip. The square in Eq.~\eqref{eq:latticemass} contributes a second-neighbor hopping $-B\lambda_2$ along $y$. Fig.~\ref{fig:lattice_edges} shows a 96-cell strip. At $E=-1.43$, four left-moving branches cross the lower gap on the $y=1$ edge and four right-moving branches cross on the opposite edge. At $E=-0.52$ the corresponding numbers are one and one. Appendix~\ref{app:lattice_chern} gives the strip matrices in Eq.~\eqref{eq:strip_blocks}.

\section{Summary}\label{sec:summary}
In summary, we have constructed two-dimensional three-band models with discrete rotational symmetry $C_N$ of arbitrary order. The construction uses spin-$1$ and spin-$1/2$ angular momentum algebras that share a Gell-Mann generator. An orbital rotation generated by this matrix advances the phases of two interorbital couplings through different angles. For couplings with momentum windings $r$ and $s$, this fixes the rotational order to $N=|r-2s|$ when $r\ne2s$. For each $N\geq3$, we obtain an isolated middle band with an order-$N$ saddle and a density of states $\rho(E)\propto |E|^{2/N-1}$.

The fivefold case requires only terms up to second order in momentum. Its energy spectrum and Berry curvature are invariant under a rotation by $2\pi/5$. With a quartic mass regularization, the continuum model supports lower-band Chern numbers $C_-=0,-1,4$. Near the zone center, the leading middle-band dispersion is proportional to $k^5\sin(5\theta)$, giving a van Hove singularity with $\rho(E)\propto |E|^{-3/5}$. A rotation by $\pi/5$ reverses the signed middle-band Berry curvature. The static dielectric function repeats under the same rotation because fivefold symmetry and the equivalence of opposite probe momenta together enforce a period of $\pi/5$.

Finally, we realized the fivefold continuum model near $\Gamma$ using short-range hopping within and between three-site square-lattice cells. The lattice density of states reproduces the predicted $-3/5$ exponent. With a constant mass, all three lattice bands have zero Chern number. For the momentum-dependent mass, the lattice phase diagram contains phases with lower-band Chern numbers $C_-=-1,0,1,2,4$. At equal coupling magnitudes, the change from $C_-=-1$ to $4$ splits into three transitions. The strip spectra show four chiral modes per edge for $C_-=4$ and one per edge for $C_-=1$. 

\begin{acknowledgments}
We thank Hang Su for useful discussions. This work was supported by Guangdong Basic and Applied Basic Research Foundation (Grant No.~2021B1515130007).
\end{acknowledgments}

\appendix
\section{Spectral invariants, characteristic equation, and band energies}\label{app:spectrum}

\subsection{Trace and determinant}\label{app:spec_coeff}
The standard Gell-Mann matrices obey $\tfrac12\tr(\lambda_a\lambda_b)=\delta_{ab}$. Applying this identity to the real coefficients in Eq.~\eqref{eq:HN} gives
\begin{equation}
\begin{aligned}
\mathcal A=\tfrac12\tr H^2
&=M^2+d_3^2+d_1^2+d_5^2+d_7^2\\
&=M^2+|F|^2+|G|^2 .
\end{aligned}
\end{equation}

To evaluate $\det H$, choose the orbital basis at fixed $\kk$ so that $G$ is real. For $G=|G|e^{\ii\gamma}\ne0$, Eq.~\eqref{eq:weights} shows that $U(-\gamma)$ sends $G$ to $|G|$ and $F$ to $F'=Fe^{-2\ii\gamma}$. The third orbital then couples only to the first, giving
\begin{equation}
H'=
\begin{pmatrix}
\operatorname{Re} F' & \operatorname{Im} F'-\ii M & -\ii |G|\\
\operatorname{Im} F'+\ii M & -\operatorname{Re} F' & 0\\
\ii |G| & 0 & 0
\end{pmatrix}.
\end{equation}
The sole nonzero entry in the last row is $\ii|G|$, and its cofactor is $-\ii|G|\operatorname{Re} F'$. Their product gives
\begin{equation}
\mathcal D=\det H=\det H' = |G|^2\operatorname{Re} F'=\operatorname{Re}(F^*G^2).
\end{equation}
The entries containing $M$ drop out of this expansion. For $G=0$ the third orbital decouples and the same formula gives zero.
For windings $r,s$, the product $F^*G^2$ acquires the factor $e^{\ii(2s-r)\theta}$ relative to its value at $\theta=0$. This gives Eq.~\eqref{eq:winding_det}. In the fivefold model, $F=\ii v\bar z$ and $G=wz^2$ give $F^*G^2=-\ii vw^2z^5$, whose real part is $+vw^2k^5\sin5\theta$.

\subsection{Characteristic polynomial}\label{app:spec_cubic}
At fixed momentum, expand the product of the three eigenvalue factors, with $i,j$ running over the band labels $-,0,+$ in ascending energy order. The result is
\begin{align}
\det(EI-H)
  &=E^3-\Big(\sum_j E_j\Big)E^2 \nonumber\\
  &\quad+\Big(\sum_{i<j}E_i E_j\Big)E-E_-E_0E_+ .
\end{align}
The coefficient of $E^2$ vanishes because $\sum_j E_j=\tr H=0$. Squaring this sum fixes the coefficient of $E$,
\begin{equation}
\sum_{i<j}E_i E_j
  =-\tfrac12\sum_j E_j^2=-\tfrac12\tr H^2=-\mathcal A .
\end{equation}
The constant term is $-E_-E_0E_+=-\det H=-\mathcal D$. Setting the polynomial to zero yields Eq.~\eqref{eq:cubic}.

\subsection{Trigonometric roots and band ordering}\label{app:spec_roots}
For $\mathcal A>0$, substitute $E=2\sqrt{\mathcal A/3}\cos\psi$ into Eq.~\eqref{eq:cubic}. This choice of scale produces the coefficients $4$ and $-3$ needed for the cosine triple-angle identity,
\begin{align}
E^3-\mathcal A E
 &=2(\mathcal A/3)^{3/2}(4\cos^3\psi-3\cos\psi)\nonumber\\
 &=2(\mathcal A/3)^{3/2}\cos(3\psi)=\mathcal D .
\end{align}
Hermiticity gives three real roots. The cubic discriminant $4\mathcal A^3-27\mathcal D^2=\prod_{i<j}(E_i-E_j)^2$ is therefore nonnegative, so the principal angle is well defined and satisfies
\begin{equation}
\psi=\tfrac13\arccos\!\left(\frac{3\sqrt{3}\,\mathcal D}
                    {2\mathcal A^{3/2}}\right),\qquad
0\leq\psi\leq\pi/3 .
\end{equation}
On this interval the cosines at $\psi$, $\psi-2\pi/3$, and $\psi-4\pi/3$ are in descending order. Each phase gives the same cosine upon tripling. Substitution in $2\sqrt{\mathcal A/3}\cos\psi$ thus yields $E_+$, $E_0$, and $E_-$ in Eq.~\eqref{eq:general_roots}, with equality at a repeated root. For $\mathcal D=0$ the formula gives $(E_-,E_0,E_+)=(-\sqrt{\mathcal A},0,\sqrt{\mathcal A})$, as follows independently from $E(E^2-\mathcal A)=0$. If $\mathcal A=0$, the trace formula forces $H=0$ and all three energies vanish.

\section{Nondegeneracy for a constant nonzero spectral mass}\label{app:gap}
Take the Hamiltonian in Eq.~\eqref{eq:general_matrix} with arbitrary $F,G$ and a constant real mass $M\ne0$. If $E$ were a repeated eigenvalue, $H-EI$ would have two independent null vectors. Its rank would be at most one, so every two-by-two minor would vanish. Rows $(1,3)$ and columns $(2,3)$ give
\begin{multline}
 \det\begin{pmatrix}\operatorname{Im} F-\ii M&-\ii\operatorname{Re} G\\ \ii\operatorname{Im} G&-E\end{pmatrix}\\
 =-E(\operatorname{Im} F-\ii M)-(\operatorname{Re} G)(\operatorname{Im} G).
\end{multline}
The imaginary part is $EM$, which forces $E=0$. Two zero eigenvalues and $\tr H=0$ would imply that all three eigenvalues vanish, hence $H=0$, contradicting $M\ne0$.

For a periodic model, scale both couplings continuously to zero at fixed $M$. This deformation stays nondegenerate, and compactness of the Brillouin zone gives a positive minimum direct gap throughout. The endpoint $M\lambda_2$ has momentum-independent eigenprojectors, so the constant-$M$ periodic bands have zero Chern numbers.

\section{Density of states near an order-\texorpdfstring{$N$}{N} saddle}\label{app:dos}
Measure $E$ from the saddle energy and consider the contribution of a single band. In a disk of radius $\Lambda$ about the saddle, retain the leading dispersion $Ck^N c_\theta$, where $c_\theta=\cos(N\theta+\chi)$ and $C\ne0$. Counting states with the measure $\dd^2 k/(2\pi)^2$ gives the local density of states per unit real-space area,
\begin{equation}
\rho_\Lambda(E)=\frac{1}{(2\pi)^2}
\int_0^{2\pi}\dd\theta\int_0^\Lambda k\,\dd k\,
\delta(E-Ck^N c_\theta).
\label{eq:dos_patch}
\end{equation}
For $E\ne0$, a ray contributes only if $E$ and $C c_\theta$ have the same sign. Its constant-energy point is $k_E(\theta)=(|E|/|C c_\theta|)^{1/N}$. If $k_E<\Lambda$, the delta function gives the inverse radial slope of the dispersion at this point. Including the polar measure yields
\begin{align}
\int_0^\Lambda k\,\dd k\,\delta(E-Ck^N c_\theta)
 &=\frac{k_E}{N|C c_\theta|k_E^{N-1}}\nonumber\\
 &=\frac{|E|^{2/N-1}}{N|C|^{2/N}}\,|c_\theta|^{-2/N}.
\label{eq:dos_radial}
\end{align}
The integral vanishes on rays with the opposite sign or with $k_E>\Lambda$.

To integrate over the allowed angles, set $\vartheta=N\theta+\chi$. A full turn of $\theta$ covers $N$ periods of $\cos\vartheta$, which cancels the factor $1/N$ from $\dd\theta=\dd\vartheta/N$. Only the half of each period with the required sign contributes. The cutoff further restricts this half-period to $|\cos\vartheta|>|E|/(|C|\Lambda^N)$. As $|E|/(|C|\Lambda^N)\to0$, the angular factor tends to
\begin{align}
2\int_0^{\pi/2}(\cos\vartheta)^{-2/N}\dd\vartheta
 &=\int_0^1 \xi^{-1/2}(1-\xi)^{-1/2-1/N}\dd\xi\nonumber\\
 &=\frac{\sqrt{\pi}\,\Gamma(\tfrac12-\tfrac1N)}
         {\Gamma(1-\tfrac1N)} .
\label{eq:dos_angular}
\end{align}
Here $\xi=\sin^2\vartheta$ gives the Euler beta integral. Its upper endpoint is integrable for $N>2$, so shrinking the angular exclusion at the nodal rays leaves a finite prefactor independent of $\Lambda$. Combining Eqs.~\eqref{eq:dos_patch}--\eqref{eq:dos_angular} gives Eq.~\eqref{eq:dosN}, including the prefactor obtained by Shtyk \textit{et al.}~\cite{Shtyk2017}. The angular phase $\chi$ drops out because the integration covers full periods.

For the fivefold saddle in Eq.~\eqref{eq:saddle5}, the amplitude is $|C|=|vw^2/M^2|$. The explicit asymptote underlying Eq.~\eqref{eq:dos5} is therefore
\begin{equation}
\rho_0(E)\sim\frac{\sqrt{\pi}\,\Gamma(3/10)}
{20\pi^2\Gamma(4/5)}
\left|\frac{M^2}{vw^2}\right|^{2/5}|E|^{-3/5}.
\label{eq:dos5_prefactor}
\end{equation}

To locate the zero-energy saddles of the periodic model, write $c_x=\cos k_x$, $c_y=\cos k_y$. For $vw\ne0$, the determinant in Eq.~\eqref{eq:square} is proportional to $\sin k_y$ times the polynomial
\begin{align}
 P(c_x,c_y)={}&(c_y-c_x)^2-(1-c_x^2)(1-c_y^2)\nonumber\\
          &+2(1-c_x^2)(c_y-c_x).
\end{align}
For $|c_x|<1$, its discriminant as a quadratic in $c_y$ is $4(1-c_x^2)^2(3+2c_x)>0$, so its zeros with $\sin k_y\ne0$ are regular. For $c_x=\pm1$, $P=(c_y-c_x)^2$ vanishes only at $c_y=c_x$. On $c_y=1$ and $c_y=-1$ the polynomial reduces to $(1-c_x)^2(3+2c_x)$ and $(1+c_x)^2(2c_x-1)$, respectively. The repeated endpoint zeros give $\Gamma$ and $\mathrm{M}$ in Eq.~\eqref{eq:lattice_dos_saddles}. At $c_x=1/2$, $c_y=-1$, the two factors of the determinant vanish linearly in independent directions, giving an ordinary saddle with local energy proportional to $\delta k_x\delta k_y$.

\section{Berry curvature and quantum metric under rotations}\label{app:geometry_rot}

\subsection{Projector identities}
For an isolated band, write $P=|u\rangle\langle u|$ and $|D_a u\rangle=(1-P)|\partial_a u\rangle$, where $\partial_a=\partial/\partial k_a$. Normalization gives $\langle u|\partial_a u\rangle+\langle\partial_a u|u\rangle=0$. The component parallel to $|u\rangle$ therefore cancels when differentiating $P$, giving
\[
\partial_aP=|D_a u\rangle\langle u|+|u\rangle\langle D_a u|.
\]
Since $\langle u|D_a u\rangle=0$, multiplying two derivatives yields
\[
(\partial_aP)(\partial_bP)=|D_a u\rangle\langle D_b u|+Q_{ab}P,
\]
where $Q_{ab}=\langle D_a u|D_b u\rangle$ as in Eq.~\eqref{eq:geometric_tensor}. Taking the trace after multiplication by $P$ selects $Q_{ab}$. Taking the trace directly gives $Q_{ba}+Q_{ab}=2g_{ab}$. Thus
\begin{align}
Q_{ab}&=\tr[P(\partial_aP)(\partial_bP)],\label{eq:projected_geometry}\\
g_{ab}&=\tfrac12\tr[(\partial_aP)(\partial_bP)].\nonumber
\end{align}
In the convention $A_a=\ii\langle u|\partial_a u\rangle$, the mixed second derivatives cancel in $\partial_x A_y-\partial_y A_x$. The term $\langle\partial_xu|P|\partial_yu\rangle=A_xA_y$ is real, so projecting the derivatives leaves their imaginary part unchanged. It follows that
\begin{align}
\Omega&=-2\operatorname{Im}\langle\partial_xu|\partial_yu\rangle
=\ii(Q_{xy}-Q_{yx})\nonumber\\
&=\ii\tr\{P[\partial_xP,\partial_yP]\},\label{eq:curvature_identities}
\end{align}
as used in Eq.~\eqref{eq:berry}.

\subsection{Unitary rotation}
Set $R=R_{\phi_N}$ and $\kk'=R\kk$. Since $H(\kk')=U_N H(\kk)U_N^\dagger$, the projector onto the same band obeys $P_j(\kk')=U_N P_j(\kk)U_N^\dagger$. The orbital matrix is independent of $\kk$, so the chain rule gives
\[
\partial'_a P_j(\kk')=\sum_{m=x,y}R_{am}\,U_N(\partial_mP_j(\kk))U_N^\dagger ,
\]
where $\partial'_a=\partial/\partial k'_a$ and $\partial k_m/\partial k'_a=R_{am}$. Inserting this expression in Eq.~\eqref{eq:projected_geometry} and using trace cyclicity gives
\begin{equation}
Q^{(j)}_{ab}(\kk')=\sum_{m,n=x,y}R_{am}R_{bn}Q^{(j)}_{mn}(\kk).
\label{eq:geometry_tensor_rotation}
\end{equation}
The real part gives $g^{(j)}(\kk')=R g^{(j)}(\kk)R^T$, proving Eq.~\eqref{eq:metric_rotation}. For the imaginary part, $Q_{xx}$ and $Q_{yy}$ are real and $Q_{yx}=Q_{xy}^*$. Thus $\operatorname{Im}Q^{(j)}_{xy}(\kk')=(R_{xx}R_{yy}-R_{xy}R_{yx})\operatorname{Im}Q^{(j)}_{xy}(\kk)$. The factor in parentheses is $\det R=1$. Equation~\eqref{eq:curvature_identities} then gives Eq.~\eqref{eq:curvature_rotation}.

\subsection{Antiunitary half-angle rotation}
Equation~\eqref{eq:allN_spectral} implies
\[
H(R_\delta\kk)\mathcal S|u_j(\kk)\rangle
=-E_j(\kk)\mathcal S|u_j(\kk)\rangle .
\]
Negating the energies exchanges the upper and lower bands and preserves the middle-band label. For an isolated band we may choose the phase locally so that $|\widetilde u(\kk)\rangle=|u_{-j}(R_\delta\kk)\rangle=\mathcal S|u_j(\kk)\rangle$. Taking derivatives with respect to the original $k_x,k_y$ and using the momentum independence of $\mathcal S$ gives
\begin{align}
\langle\partial_x\widetilde u|\partial_y\widetilde u\rangle
&=\langle\mathcal S\partial_xu_j|\mathcal S\partial_yu_j\rangle\nonumber\\
&=\langle\partial_xu_j|\partial_yu_j\rangle^*.
\label{eq:antiunitary_overlap}
\end{align}
Complex conjugation reverses the imaginary part. On the left, the chain rule from $\kk$ to $R_\delta\kk$ contributes $\det R_\delta=1$ to the antisymmetric part, just as for the full rotation. Taking $-2\operatorname{Im}$ of Eq.~\eqref{eq:antiunitary_overlap} therefore gives $\Omega_{-j}(R_\delta\kk)=-\Omega_j(\kk)$. Relabeling $j\leftrightarrow -j$ gives Eq.~\eqref{eq:curvature_halfstep}.

\section{Continuum Berry flux and numerical verification}\label{app:flux}
At fixed $M,w\neq0$, deform $v$ continuously to zero. No finite-momentum gap closes. The limiting band projectors depend on the polar angle $\theta$. At fixed $\theta$, the term proportional to $v$ changes the projectors by $O(k^{-1})$ at large $k$, since it grows only linearly in $k$. The boundary contribution to the change in the integrated curvature therefore vanishes. At $v=0$ the Hamiltonian belongs to the spin-one algebra generated by $(\lambda_2,\lambda_5,\lambda_7)$. Its curvature is
\begin{equation}
\Omega_-(k)=\frac{4Mw^2k^2}{(M^2+w^2k^4)^{3/2}},\quad
\Omega_0=0,\quad\Omega_+=-\Omega_-.
\end{equation}
Radial integration gives
\begin{equation}
\widetilde C_-=\int_0^\infty
\frac{4Mw^2k^3\dd k}{(M^2+w^2k^4)^{3/2}}=2\sgn M,
\end{equation}
which establishes Eq.~\eqref{eq:unregflux}.

For independent numerical checks, Eq.~\eqref{eq:kubo} was evaluated using direct Hermitian diagonalization. We integrate with Gauss--Legendre nodes on the finite interval $0<(2/\pi)\arctan k<1$, which covers all $k>0$. Each radial weight includes the Jacobian of this change of variable. A uniform angular midpoint rule covers $[0,2\pi)$. The original model was checked with 240 radial and 600 angular points, with a lower-resolution comparison. The winding-two regularized phase required refinement to 400 radial and 800 angular points. Table~\ref{tab:numerics} reports the normalized flux for the tested parameter sets.

\begin{table}[!tbp]
\caption{Verified normalized Berry fluxes, in ascending band order, with $v=w=1$. The tabulated mass $M(0)$ equals $M$ for a constant mass and $M_0$ for the quartic regularization. For $B=0$, the entries give the normalized Berry fluxes through the momentum plane. For $B=0.2$, the quartic mass fixes the band projectors at infinity, and the entries give the Chern numbers of the regularized continuum bands. Parameters use chosen dimensionless units. The maximum deviation from the listed integers in these tests was below $10^{-9}$.}
\label{tab:numerics}
\begin{ruledtabular}
\begin{tabular}{ccc}
$B$&$M(0)$&Flux or Chern tuple\\
\hline
0&$0.4$&$(2,0,-2)$\\
0&$-0.4$&$(-2,0,2)$\\
0.2&$-0.4$&$(0,0,0)$\\
0.2&$0.3$&$(-1,0,1)$\\
0.2&$1.5$&$(4,0,-4)$
\end{tabular}
\end{ruledtabular}
\end{table}

\section{Gap closings and Chern numbers of the regularized model}\label{app:regproof}
For $M(k)=M_0-Bk^4$, the pointwise argument of Appendix~\ref{app:gap} implies that a band crossing requires $M(k)=0$. At such a momentum the cubic discriminant can be written as a sum of nonnegative terms,
\begin{align}
4\mathcal A^3-27\mathcal D^2
 ={}&\big(|G|^2-2|F|^2\big)^2\big(4|G|^2+|F|^2\big)\nonumber\\
 &+27|F|^2|G|^4\cos^2(5\theta).
\end{align}
For $k>0$ and $vw\ne0$, the two terms vanish together only if $|G|^2=2|F|^2$ and $|\sin5\theta|=1$. Using $|F|=|v|k$ and $|G|=|w|k^2$ gives $k=\sqrt{2}\,|v/w|$ and hence $M_0=M_c=4Bv^4/w^4$, as in Eq.~\eqref{eq:finiteclosings}. At the origin a crossing occurs at $M_0=0$.

For $M_0<0$, $M(k)$ is negative everywhere. Scaling the two couplings to zero gives three momentum-independent projectors and zero Chern numbers. For $0<M_0<M_c$, one may scale $w$ to zero. The threshold $M_c$ increases under this deformation, so no gap closes. The remaining $A,B$ block is
\begin{equation}
h_{AB}=v k_x\sigma_x+M(k)\sigma_y+v k_y\sigma_z,
\end{equation}
and the middle state is decoupled. Writing $h_{AB}=\bm d\cdot\bm\sigma$ and $\hat{\bm d}=\bm d/|\bm d|$, the lower-band curvature in the convention of Eq.~\eqref{eq:berry} is $\Omega_-=\tfrac12\hat{\bm d}\cdot(\partial_x\hat{\bm d}\times\partial_y\hat{\bm d})$. Substitution gives $k\Omega_-=\tfrac12\partial_k[M(k)/\sqrt{M(k)^2+v^2k^2}]$. The quantity in brackets goes from $+1$ to $-1$, so radial integration gives $C_-=-1$.

For $M_0>M_c$, scaling $v$ to zero lowers $M_c$ without closing the gap. The quadratic coupling winds twice, so a lower-band eigenstate can be chosen as $|u_-(k,\theta)\rangle=e^{-2\ii\theta\lambda_2}|u_-(k,0)\rangle$. Its angular Berry connection is
\[
 A_\theta=\ii\langle u_-|\partial_\theta u_-\rangle
 =2\langle\lambda_2\rangle_-
 =-\frac{2M(k)}{\sqrt{M(k)^2+w^2k^4}} .
\]
The last equality follows from $\langle\lambda_2\rangle_-=\partial E_-/\partial M$ at fixed $k$. In this gauge $A_k$ is independent of $\theta$, so the polar Berry curvature is $\partial_k A_\theta$. Its integral gives the difference of the endpoint values,
\begin{equation}
 C_-=A_\theta(\infty)-A_\theta(0)
 =2[\sgn(M_0)+\sgn(B)]=4.\label{eq:spinone_chern}
\end{equation}
The middle-band Chern number vanishes by Eq.~\eqref{eq:berryPH}, and the upper-band value is the opposite. Reversing the sign of $v$ amounts to the orientation-preserving map $\kk\to-\kk$. Reversing the sign of $w$ amounts to changing the phase of orbital $C$ by $\pi$. Both operations preserve the Chern numbers.

\section{Full-zone transitions and strip Hamiltonian}\label{app:lattice_chern}
Appendix~\ref{app:gap} rules out a degeneracy wherever $M(\kk)\ne0$. On $M(\kk)=0$, the cubic invariants give the exact factorization
\begin{align}
4\mathcal A^3-27\mathcal D^2
={}& (|G|^2-2|F|^2)^2(4|G|^2+|F|^2)\nonumber\\
&+27[\operatorname{Im}(F^*G^2)]^2 .
\end{align}
Both terms must vanish, proving Eq.~\eqref{eq:lattice_closing}. A lower-gap touching has $\operatorname{Re}(F^*G^2)>0$ (two equal negative eigenvalues). Its partner at $-\kk$ touches in the upper gap. The points where $F=G=0$ give the triple crossings at $\Gamma$ and $\mathrm M$ for $vw\ne0$.

For an explicit parametrization put $\eta=v^2/(2w^2)$ and $h=M_0/B$. The lines $k_x=0$ and $k_x=\pi$ satisfy the phase condition $\operatorname{Im}(F^*G^2)=0$. Solving the magnitude and mass conditions on these lines gives, respectively,
\begin{equation}
h=16\left(\frac{\eta}{1+\eta}\right)^2,\qquad
h=16\left(\frac{\eta+2}{1+\eta}\right)^2 .
\label{eq:lattice_axial}
\end{equation}
Away from these lines write $\tan(k_x/2)+\ii\tan(k_y/2)=R e^{\ii\vartheta}$. Substituting the half-angle identities in $F^*G^2$ gives $(4+R^2)\cos(5\vartheta)=R^2\cos\vartheta$. With $d=\cos(2\vartheta)$ this fixes $R^2=4(4d^2-2d-1)/(2+2d-4d^2)$. The magnitude condition and $M(\kk)=0$ then reduce to
\begin{align}
 \eta(d)&=8d-4/d-1/d^2,\nonumber\\
 h(d)&=\left[\frac{16d^4-12d^2+1}{d^2(2d^2-1)}\right]^2 .
\label{eq:lattice_offaxis}
\end{align}
The allowed intervals are $-1/2<d<(1-\sqrt5)/4$ and $(1+\sqrt5)/4<d<1$, from $0<R^2<\infty$. On the omitted edge $k_y=\pi$, $F$ is imaginary and $G$ is real, so there are no further two-band crossings. Equations~\eqref{eq:lattice_axial} and \eqref{eq:lattice_offaxis}, together with $h=0,64$, exhaust the full zone.

One can assign the Chern numbers by starting from zero at $h<0$ and adding the charges of the lower-gap touchings in order of increasing $h$. At a simple two-band touching, put $L=|G|^2-2|F|^2$ and $P=\operatorname{Im}(F^*G^2)$. Rotate the $A,B$ basis so that $G$ is real, and choose the phase of orbital $C$ to make its matrix element real. In the degenerate subspace the three Pauli coefficients to linear order are proportional to $-P$, $M(\kk)$, and $-L$, with positive scale factors. With Eq.~\eqref{eq:berry} the jump at a lower-gap touching is thus $\operatorname{sgn}[\partial_{k_x}L\,\partial_{k_y}P-\partial_{k_y}L\,\partial_{k_x}P]$. Evaluating these derivatives gives the charge of each branch.
\begin{itemize}
\item Each triple crossing at $h=0,64$ gives $-1$. The linear $A,B$ Dirac block has the same orientation at the two momenta, and the coupling to $C$ starts quadratically.
\item The $k_x=0$ branch gives $+1$. The $k_x=\pi$ branch gives $\operatorname{sgn}(\eta-3)$ for $\eta\ne3$.
\item The positive-$d$ branch gives $+2$. On the negative interval $\eta(d)$ has a single maximum, $\eta_*\simeq0.563124$. When two negative roots exist, the smaller $d$ gives $-2$ and the larger gives $+2$. The two units per branch come from two symmetry-related lower-gap touchings.
\end{itemize}
At $\eta=\eta_*$ the two negative roots coincide. The direct gap closes with zero net Chern transfer. At $\eta=3$ the positive branch meets the $k_x=\pi$ branch at $h=25$, giving a net jump of $+1$. These rules give the phase boundaries and Chern numbers in Fig.~\ref{fig:lattice_phase}. At $v=0$ and $w\ne0$ the pure spin-one model has $C_-=4$ for $0<h<64$. For $w=0$ and $v\ne0$, the doublet and singlet give $C_-=-1$ for $0<h<16$ and $+1$ for $16<h<64$. The bands are trivial outside those intervals and the endpoints are gapless. For $B<0$, complex conjugation followed by $\operatorname{diag}(1,1,-1)$ relates simultaneous reversal of $B$ and $M_0$ to a reversal of the Berry curvature. The $B=0$ model reduces to the constant-mass case in Sec.~\ref{sec:lattice_chern}.

For the strip in Fig.~\ref{fig:lattice_edges}, $k_x$ is conserved. The block $H_0$ acts within each row, while $T_1$ and $T_2$ connect rows separated by one and two lattice spacings along $y$, respectively. With $c=2-\cos k_x$, these blocks are
\begin{align}
H_0={}& v\sin k_x\,\lambda_1+(M_0-4Bc^2-2B)\lambda_2
     -2w\cos k_x\,\lambda_5,\nonumber\\
T_1={}& 4Bc\lambda_2+w\lambda_5
     -\tfrac{\ii}{2}(v\lambda_3+2w\sin k_x\,\lambda_7),\nonumber\\
T_2={}&-B\lambda_2 .\label{eq:strip_blocks}
\end{align}
Open boundaries along $y$ retain only hoppings whose endpoints both lie within the strip.

\end{document}